\documentclass[12pt]{article}

\usepackage{amsmath,amssymb,cite,float,fullpage,graphicx,nicefrac,slashed,authblk,stix,bbm,comment,titlesec,booktabs,microtype}
\usepackage{multirow}
\usepackage{hyperref}
\usepackage[T1]{fontenc}
\usepackage[table]{xcolor}
\titleformat*{\section}{\Large\bfseries\raggedright}
\renewcommand{\arraystretch}{1.5}

\newcommand{\cL}          {\mathcal{L}}

\newcommand{\cO}          {\mathcal{O}}

\newcommand{\PW}{\mathrm{W}}

\newcommand{\sineff}[1]{\sin^2{\theta^{#1}_\text{eff}}}
\newcommand{\mev}{\,\text{MeV}}
\newcommand{\gev}{\,\text{GeV}}

\usepackage[normalem]{ulem}

\title{GRIFFIN version 1.2: Adding higher-order corrections and SMEFT contributions}
\author[a]{Lisong Chen}
\author[b]{Ayres Freitas}
\author[b]{E. Jackson Wallace}
\affil[a]{{\small PRISMA$^{++}$ Cluster of Excellence and Institute for Nuclear Physics, \\
Johannes Gutenberg-University, 55099 Mainz, Germany}}
\affil[b]{\small Pittsburgh Particle-physics Astro-physics \& Cosmology Center
(PITT-PACC),\\ Department of Physics \& Astronomy, University of Pittsburgh,
Pittsburgh, PA 15260, USA}
\date{} 

\begin{document}

\maketitle

\begin{abstract}
This paper describes updates to the modular, object-oriented C++ library GRIFFIN, designed to describe electroweak scattering processes to high precision. Since version 1.0, GRIFFIN has been expanded to include fermion scattering for identical initial- and final- state fermions, as well as fermionic electroweak NNLO and mixed electroweak-strong off-resonant contributions to fermionic scattering. In addition, we now add technical improvements as well as two large updates to the library. First, we incorporate the recent calculation of fermionic NNLO electroweak corrections to the off-resonance matrix elements. Moreover, the leading-order effects from the Standard Model Effective Field Theory (SMEFT) to electroweak pseudo-observables (EWPOs) and matrix elements have been introduced. These additions, together with some technical improvements, provide more precise and robust SM predictions and allow one to perform SMEFT fits to electroweak precision data with state-of-the-art SM baseline predictions.
\end{abstract}


\section{Introduction}
Precision studies of fermionic scattering or decay processes near the Z-boson resonance are vital for probing the details of the Standard Model (SM) and for looking for evidence of physics Beyond the Standard Model (BSM). These results are typically presented in terms of electroweak pseudo-observables (EWPOs) such as effective Z-fermionic couplings and the effective weak mixing angle $\sineff{f}$~\cite{ALEPH:2005ab}. This has been done to high precision at past and ongoing experiments such as LEP~\cite{ALEPH:2005ab}, the TeVatron~\cite{CDF:2018cnj} and the LHC~\cite{ATLAS:2018gqq,CMS:2018ktx}. Proposed experiments such as the HL-LHC~\cite{ATLAS:2019mfr}, FCC-ee~\cite{FCC:2018evy}, CEPC~\cite{CEPCStudyGroup:2018ghi}, ILC~\cite{ILC:2013jhg,Bambade:2019fyw}, or CLIC~\cite{CLICdp:2018cto}
promise to probe these processes with even higher experimental precision, increasing the need for fast, effective methods to evaluate the theoretical values of EWPOs and related quantities.

GRIFFIN (Gauge-invariant Resonance In Four Fermion INteractions) is a \texttt{C++} package designed to provide high-precision calculations of electroweak scattering or decay processes~\cite{Chen:2022dow}. This includes a description of typical EWPOs as well as other contributions to fermion scattering processes such as box diagrams. The package has a modular object-oriented structure that is well suited for controlled extensions with new higher-order corrections, BSM models, and new processes. In version 1.0, GRIFFIN contained a description for $f\bar{f}\to f'\bar{f}'$ scattering including NNLO and partial higher-order corrections in the SM on the Z-resonance and NLO corrections off-resonance. Since then, GRIFFIN version 1.1  contained updates which included a description of scattering with identical initial and final-state fermions and the $\cO(\alpha_f\alpha_s)$ off-resonant contributions to fermion scattering ($\alpha_f$ representing a closed fermion loop).

The new GRIFFIN version 1.2 presented here contains two major improvements on top of that: Following the work on the NNLO electroweak corrections to $f\bar{f}\to f'\bar{f}'$ scattering from diagrams containing closed fermion loops by two of the authors~\cite{Freitas:2025vax}, these corrections have been implemented in the description of the off-resonance matrix elements in GRIFFIN.

In addition, GRIFFIN up to version 1.1 only included SM contributions to these processes. One convenient way to parametrize BSM corrections is to use the Standard Model Effective Field Theory (SMEFT)~\cite{Brivio:2017vri}. The SMEFT adds all additional higher-dimensional operators that still obey the fundamental symmetries of the SM. GRIFFIN 1.2 contains tree-level SMEFT contributions to EWPOs and fermion scattering matrix elements. The modular object-oriented structure of GRIFFIN enables the seamless combination of these SMEFT effects with the most precise available SM predictions, thus allowing SMEFT fits to be performed on EWPOs to high orders of precision. 

This paper is organized as follows. Section~\ref{sec:GRIFFIN} summarizes the structure by which the package calculates EWPOs and scattering matrix elements and gives a description of the parametrization of the electroweak couplings. Section~\ref{sec:updates} describes updates to GRIFFIN between the initial publication~\cite{Chen:2022dow} and this release as well as improvements in the structure of the library. Section~\ref{sec:v1.1} describes the addition of Bhabha scattering and off-resonant $\cO(\alpha_f\alpha_s)$ corrections, while section~\ref{sec:v1.2} discusses code reorganization done in version 1.2.
Section~\ref{sec:NNLO} details the implementation of the off-resonance NNLO electroweak corrections. This includes a description of how overlap with the Z-resonance corrections is removed, as well as some technical details of the implementation. In section~\ref{sec:SMEFT}, we detail the addition of the tree-level SMEFT corrections to the EWPOs and matrix elements, as well as how this impacts the treatment of input parameters. Finally, section~\ref{sec:summ} provides a brief summary and outlook.
The full source code and manual for version 1.2 are available at \url{https://github.com/lisongc/GRIFFIN/releases#release-v1.2}.


\section{GRIFFIN summary}
\label{sec:GRIFFIN}

\paragraph{GRIFFIN Structure}

In GRIFFIN, the fermionic scattering matrix element for massless
external fermions is decomposed into the following Dirac structures:
\begin{equation}
\begin{aligned}
    \mathcal{M}
    ={}& M_{VV}\gamma_\mu \otimes \gamma^\mu
       - M_{VA}\gamma_\mu \otimes \gamma^\mu\gamma^5
       - M_{AV}\gamma_\mu\gamma^5 \otimes \gamma^\mu \\
       &+ M_{AA}\gamma_\mu\gamma^5
                  \otimes \gamma^\mu\gamma^5
       - M_{SS}\mathbbm{1}\otimes\mathbbm{1}
       + M_{PP}\gamma^5\otimes\gamma^5,
\end{aligned}
\label{eq:current-decomposition}
\end{equation}
where $\otimes$ represents the product of the initial- and
final-state fermion spinor chains in the $s$-channel ordering.
For identical initial- and final-state fermions, as in Bhabha
scattering, additional $t$-channel photon and Z exchange
contributions involve a different pairing of the external spinors.
Fierz rearrangements express these contributions in the same
spinor ordering as eq.~\eqref{eq:current-decomposition},
generating scalar--scalar ($SS$) and pseudoscalar--pseudoscalar
($PP$) structures alongside the vector and axial-vector structures.
The coefficients $M_{SS}$ and $M_{PP}$ therefore account for
these additional components of the $t$-channel gauge-boson exchange.
	
One can then calculate the differential cross-section:
	\begin{align}
		\frac{d\sigma}{d\cos{\theta}} & = \frac{C s}{32\pi}\Big[(1+c_\theta^2)\big(|M_{VV}|^2+|M_{VA}|^2+|M_{AV}|^2+|M_{AA}|^2\big) \nonumber \\
		& +4c_\theta \text{Re}\{M_{VV}M_{AA}^*+M_{VA}M_{AV}^*\} + |{M_{SS}}|^2 + |M_{PP}|^2 \\
		& -2P_f(1+c_\theta^2)\text{Re}\{M_{VV}M_{AV}^*+M_{VA}M_{AA}^*\} \nonumber \\
		& -4P_fc_\theta \text{Re}\{M_{VV}M_{VA}^*+M_{AV}M_{AA}^*\}\Big], \nonumber
	\end{align}
where $C=N_c^{final}/N_c^{initial}$, $\cos{\theta}$ is the cosine of the scattering angle in the center-of-mass frame, $\sqrt{s}$ is the center-of-mass energy, $P_f$ is the polarization of the incoming fermion $f$, and the initial- and final-state fermions are treated as massless.

GRIFFIN (version 1.1 and later) handles both the Z-resonant and non-resonant parts of the calculation by splitting it into two pieces:
	\begin{equation}
		M_{ij} = \frac{R_{ij}}{s-s_0} + M_{ij}^\text{offZ} , \qquad i,j \in \{\mathrm{V},\mathrm{A},\mathrm{S},\mathrm{P}\},
    \label{eq:pole-exp}
	\end{equation}
where $s_0\equiv M_Z^2-iM_Z\Gamma_Z$ and $R_{ij}$ is the first term in a Laurent expansion around the pole:
    \begin{equation}
        M_{ij} = \frac{R_{ij}}{s-s_0} + S_{ij} + S'_{ij}(s-s_0)+... \label{eq:pole-exp2} 
    \end{equation}

The non-resonant remainder, $M_{ij}^\text{offZ}$, is obtained from two parts: 
    \begin{equation}
    M_{ij}^\text{offZ} = M_{ij}^\text{noexp} - M_{ij}^{R,M_Z^2}, \qquad
        M_{ij}^{R,M_Z^2} = {\cal T}_{-1}\{M_{ij}^\text{noexp}\},
        \label{eq:Msub}
    \end{equation}
Here $M_{ij}^\text{noexp}$ is the matrix element computed without any expansion and without Dyson resummation, whereas $M_{ij}^{R,M_Z^2}$ captures the singular pole terms of $M_{ij}^\text{noexp}$ at $s=M_Z^2$. The operator ${\cal T}_n$ denotes a Laurent expansion about $s=M_Z^2$ up to and including order $n$. The subtraction of $M_{ij}^{R,M_Z^2}$ is necessary to avoid double counting between $M_{ij}^\text{noexp}$ and the resonance term in eq.~\eqref{eq:pole-exp}.

To calculate the leading matrix element term, one defines the following vertex factors:
    \begin{align}
		Z_{Vf}(s) & = v_f^Z(s) + v_f^\gamma(s)\frac{\Sigma_{\gamma Z}(s)}{1+\Sigma_{\gamma\gamma}(s)} ,\label{eq:ZVf} \\
		Z_{Af}(s) & = a_f^Z(s) + a_f^\gamma(s)\frac{\Sigma_{\gamma Z}(s)}{1+\Sigma_{\gamma\gamma}(s)} ,\label{eq:ZAf} \\
		\Sigma_Z(s) & = \Sigma_{ZZ}(s)-\frac{[\Sigma_{\gamma Z}(s)]^2}{s+\Sigma_{\gamma\gamma}(s)}, \\
        G_{Vf}(s) &= v_f^\gamma(s), \qquad
        G_{Af}(s) = a_f^\gamma(s).
	\end{align}
Here $v^V_f$ ($a^V_f$) is the renormalized vector (axial-vector) vertex form factor between the gauge boson $V=Z,\gamma$ and the fermion $f$. $\Sigma_{V_1V_2}$ is the renormalized self-energy between gauge bosons $V_1$ and $V_2$. Further details on the calculation of $R$, as well as the treatment of IR divergences and the expansion of these terms in loop order, can be found in the original GRIFFIN paper~\cite{Chen:2022dow}. However, it is important to note that the vertex factors can be used to calculate the form factors $F_{A,V}$ and the effective electroweak mixing angle, which can be used to calculate EWPOs of interest and which GRIFFIN uses in its calculation of the pole coefficient $R$:
	\begin{align}
		\sineff{f} & = \frac{1}{4|Q_f|}\left[1-\text{Re}\frac{Z_{Vf}}{Z_{Af}}\right]_{s=M_Z^2} \label{eq:sineff} \\
		F_A^f & = \left[\frac{|Z_{Af}|^2}{1+\text{Re}\Sigma'_Z}-\frac{1}{2}M_Z\Gamma_Z|a^Z_{f(0)}|^2\text{Im}\Sigma''_Z\right]_{s=M_Z^2} + \mathcal{O}(\alpha^3) \label{eq:FA} \\
		F_V^f & = \left[\frac{|Z_{Vf}|^2}{1+\text{Re}\Sigma'_Z}-\frac{1}{2}M_Z\Gamma_Z|v^Z_{f(0)}|^2\text{Im}\Sigma''_Z\right]_{s=M_Z^2} + \mathcal{O}(\alpha^3) \\
		& = F_A^f\left[(1-4|Q_f|\sineff{f})^2+\left(\text{Im}\frac{Z_{Vf}}{Z_{Af}}\right)^2\right],
	\end{align}

\paragraph{Parametrizations}
By default, GRIFFIN defines the electroweak couplings through the parameter set $\alpha(0)$, $M_W$, $M_Z$. There is also the possibility to produce results for another commonly used parameter set: $\alpha(0)$, $M_Z$, $G_\mu$. In this case, GRIFFIN still uses form factors and matrix elements given in terms of $\alpha(0)$, $M_W$ and $M_Z$, but it computes $M_W$ iteratively through the following equation:
\begin{equation}
    G_\mu = \frac{\pi \alpha}{\sqrt{2}M_W^2(1-M_W^2/M_Z^2)}(1+\Delta r). \label{eq:Gmu}
\end{equation}
Here, $\Delta r$ incorporates higher-order corrections to the Fermi constant.


\section{Updates to GRIFFIN since version 1.0}
\label{sec:updates}

\subsection{Versions 1.1 and 1.1.1}
\label{sec:v1.1}

GRIFFIN~1.1 was
released in November 2024 on GitHub \cite{griffin1.1}. This version contained
several updates from the original release (version 1.0) that merit discussion here. 

An important change is a difference in how the matrix
element $M_{ij}$ is calculated. Previously, the $S$ and $S'$
terms in eq.~\eqref{eq:pole-exp2} were excluded from
$M_{ij}^\text{offZ}$ and added separately:
\begin{equation}
    M_{ij} = \frac{R_{ij}}{s-s_0} + S_{ij} + S'_{ij}(s-s_0) + M_{ij}^\text{noexp} - {\cal T}_{1}\{M_{ij}^\text{noexp}\}. \label{eq:old-pole-exp}
\end{equation}
It is straightforward to verify that the $S$ and $S'$ terms in eq.~\eqref{eq:old-pole-exp} cancel against the terms of order 0 and 1 in ${\cal T}_{1}\{M_{ij}^\text{noexp}\}$. Thus, the construction in eq.~\eqref{eq:pole-exp} (used in version 1.1 and later) delivers the same result as eq.~\eqref{eq:old-pole-exp} (used in version 1.0), but its implementation is more efficient.
The SM predictions for $S$ and $S'$ provided in version 1.0
are kept in later versions of GRIFFIN for legacy reasons,
but they are not used for the calculation of matrix elements,
and they are not being updated with new higher-order results.

In addition, version 1.1 added support for fermion scattering
with identical initial- and final-state fermions, including
Bhabha scattering. The corresponding $t$-channel contributions
are incorporated through the extended current basis discussed
under Section \ref{sec:GRIFFIN}, including the scalar and
pseudoscalar structures arising from Fierz rearrangements
of $t$-channel gauge-boson exchange.

The last major update in GRIFFIN~1.1 is the addition of $\cO(\alpha_f\alpha_s)$ corrections to off-resonant contributions to fermionic scattering. Here $\alpha_f$ denotes electroweak corrections with a closed fermion loop. These corrections involve two-loop self-energy diagrams with multiple independent mass parameters that were computed with the methods described in Ref.~\cite{Chen:2020xot}. While the evaluation of the required two-loop master integrals takes only a few seconds for each parameter point, this is still too slow for a direct implementation in GRIFFIN. Therefore, the off-resonant $\cO(\alpha_f\alpha_s)$ corrections were incorporated by using numerical grids, which are valid within the following parameter ranges:
\begin{align}
&M_H/M_Z = 0.274...2.47, & &M_W/M_Z = 0.8795...0.8840, & &m_t/M_Z = 1.70...2.14, \notag \\
&\sqrt{s}/m_t = 0.1...6.48. 
\end{align}
With $M_Z = 91.1535 \gev$ they correspond to the mass ranges
\begin{align}
&M_H = 25...225 \gev, & &M_W = 80.17...80.60 \gev, & &m_t = 155...195 \gev, \notag \\
&\sqrt{s} = 20...1000 \gev. 
\end{align}

Additionally, some minor changes to the code for the purpose of fixing errors and inefficiencies, as well as adding the use of \texttt{cmake} for compiling GRIFFIN, were made.

GRIFFIN version 1.1.1 was released in May 2025 on GitHub \cite{griffin1.1.1}. This version fixes a bug in version 1.1 where the $\cO(\alpha_f\alpha_s)$ corrections had an instability near the Z-resonance.

\subsection{Version 1.2}
\label{sec:v1.2}

Version 1.2 includes additional NNLO contributions to the off-resonance
matrix elements in the SM and introduces the leading effects of
dimension-six operators in the SMEFT. The implementation of these two extensions is described in
Sections~\ref{sec:NNLO} and~\ref{sec:SMEFT}, respectively.

To accommodate these extensions, the code has been reorganized around
a common set of classes for input parameters, form factors and matrix
elements. The SM and SMEFT implementations share these classes and the
underlying numerical routines. In particular, the SMEFT classes take
the corresponding SM classes as template arguments. This allows the
SM perturbative order to be selected independently for the determination
of $M_W$ from $G_\mu$, the form factors $F_{V,A}$, $\sineff{f}$, and the matrix elements $M_{ij}$.

The input interface now uses \texttt{C++} enumerations in place of preprocessor macros to identify input parameters, fermion flavors, currents, and Wilson coefficients. Particularly, the labels for the W and Z masses and widths no longer depend on which headers are included. For example, \texttt{MW} and
\texttt{MWc} denote the W mass in the running-width and complex-pole
schemes, respectively. The new class \texttt{SMEFTInput} stores the scale $\Lambda$ alongside the SM parameters and extends the existing
\texttt{set()} and \texttt{get()} methods to Wilson coefficients with
zero, two, or four flavor indices.

The separation of the pole residue from the off-resonance contribution
in eq.~\eqref{eq:pole-exp} is preserved. The new class
\texttt{mat\_SMNNLO2} extends the off-resonance part of the
matrix element with fermionic electroweak NNLO corrections, but it inherits the calculation of $R_{ij}$ from
\texttt{mat\_SMaas}.

The utilities in \texttt{tools.h} have been extended beyond the
calculation of partial and total Z widths. In earlier versions,
the user had to combine the individual $M_{ij}$ to obtain the
unpolarized differential cross section $d\sigma/d\cos\theta$.
The new class \texttt{DifferentialCrossSection} performs this
calculation for both SM and SMEFT matrix elements. The same routine
for combining the amplitudes can also be used with values of $M_{ij}$
supplied directly by the user.

The revised class design also addresses memory leaks in earlier versions. In earlier versions, some form-factor and matrix-element objects did not release all the memory they allocated. If the program created new objects at each scan point, memory usage could increase steadily. In version 1.2, smart pointers automatically release internally allocated objects when their owner is destroyed.

For more details, please refer to the updated manual.


\section{NNLO electroweak corrections to off-resonance matrix elements}
\label{sec:NNLO}

The structure of GRIFFIN allows one to easily add new higher-order corrections. This section describes the implementation of the recent calculation of fermionic NNLO electroweak corrections to fermion-pair production.

\begin{figure}
   	\begin{tabular}{@{}ccc@{}} \includegraphics[width=0.25\textwidth]{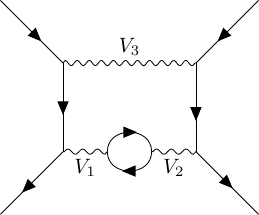} &  \includegraphics[width=0.3\textwidth]{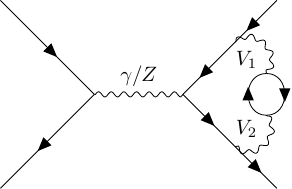} & \includegraphics[width=0.32\textwidth]{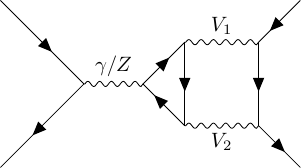} \\[-2ex]
    (a) & (b) & (c) \\
    \multicolumn{2}{c}{\includegraphics[width=0.3\textwidth]{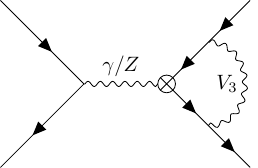}} & \includegraphics[width=0.32\textwidth]{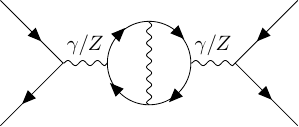}\\[-2ex]
    \multicolumn{2}{c}{(d)} & (e)
    \end{tabular}
  	\caption{Example diagrams for second-order electroweak corrections to fermion scattering. $V_i=\gamma/Z/W$ indicates an SM gauge boson. The cross in diagram (d) indicates a counterterm.}
    \label{fig:diags1}
\end{figure}

The implementation is currently restricted to non-identical fermion types in the initial and final states, \emph{i.e.} $f\bar{f} \to f'\bar{f}'$ with $f \neq f'$ and $f,f' \in \{e,\mu,\tau,u,d,c,s\}$. The case of initial/final bottom (and top) quarks is also not currently available due to the unique top-quark dependence in the loops.

Since previous versions of GRIFFIN already contain NNLO corrections to the Z-pole contribution $R_{ij}$ in eq.~\eqref{eq:pole-exp}, the new contributions discussed here are the NNLO electroweak corrections to the off-resonance $M_{ij}^{\rm offZ}$ term. This contribution is obtained by computing the full two-loop matrix element with purely real Z-propagators, $1/(q^2-M_Z^2)$, and subtracting from it the singular terms $M_{ij}^{R,M_Z^2}$; see eq.~\eqref{eq:Msub}. For diagrams with self-energy and vertex corrections, such as Fig.~\ref{fig:diags1}~(b,c,d, and e), the construction of this subtraction is relatively straightforward. One can write
\begin{align}
    M_{ij(2)}^{\rm offZ,V+S} &= -Z_{if(0)}Z_{jf'(0)}\frac{\widetilde{\Sigma}_{Z(2)}(s)}{(s-M_Z^2)^2}
    - \frac{Z_{if(0)}\,\widetilde{Z}_{jf'(2)}(s) + \widetilde{Z}_{if(2)}(s)\,Z_{jf'(0)}}{s-M_Z^2} \notag \\
    & \quad + \frac{Z_{if(1)}(s)\, Z_{jf'(1)}(s) - Z_{if(1)}(M_Z^2)\, Z_{jf'(1)}(M_Z^2)}{s-M_Z^2} \notag \label{eq:moffZ2} \\
    & \quad + \frac{1}{s} \Bigl[ G_{if(0)}\,G_{if(2)}(s) + G_{if(2)}(s)\,G_{if(0)} + G_{if(1)}(s)\,G_{if(1)}(s) \notag \\
    & \quad - \bigl( G_{if(0)}\,G_{if(1)}(s) + G_{if(1)}(s)\,G_{if(0)} \bigr) \tfrac{\Sigma_{\gamma\gamma(1)}(s)}{s} + G_{if(0)}\,G_{if(0)} \Bigl( \Bigl( \tfrac{\Sigma_{\gamma\gamma(1)}(s)}{s} \Bigr)^2 - \tfrac{\Sigma_{\gamma\gamma(2)}(s)}{s} \Bigr) \Bigr],
    \\[1ex]
    \widetilde{\Sigma}_{Z(2)}(s) &\equiv
    \bigl(1-{\cal T}_1\bigr)\biggl( \Sigma_{Z(2)}(s) - \frac{[\Sigma_{Z(1)}(s)]^2}{s-M_Z^2} \biggr),
    \\[1ex]
    \widetilde{Z}_{if(2)}(s) &\equiv \bigl(1-{\cal T}_0\bigr)\biggl( Z_{if(2)}(s) - \frac{Z_{if(1)}(s)\,\Sigma_{Z(1)}(s)}{s-M_Z^2} \biggr),
\end{align}
where the subscripts $(n)$ indicate the loop order, and $\Sigma_Z$, $Z_{if}$, $G_{if}$, and ${\cal T}_n$ have been introduced in section~\ref{sec:GRIFFIN}. Derivatives of the self-energy and vertex factors were computed with the approach described, \emph{e.g.}, in Ref.~\cite{Freitas:2014hra}. One can see that the expression \eqref{eq:moffZ2} is regular in the limit $s\to M_Z^2$.

Most of the box diagrams do not have any resonant behavior for $s \to M_Z^2$, but exceptions occur for the cases $V_1V_2$--$V_3$ = $\gamma$Z--$\gamma$ and ZZ--$\gamma$, with $V_{1,2,3}$ referring to the bosons in Fig.~\ref{fig:diags1}~(a). In these diagram classes, the Z-pole feature occurs when the center-of-mass energy is close to $M_Z$ and the loop momentum of the $V_3$-photon becomes soft. To properly remove this Z-pole singularity from $M_{ij(2)}^{\rm offZ}$, one needs to construct a subtraction term by applying expansion by regions to the box diagrams in the soft-$V_3$-photon limit (see also Ref.~\cite{Dittmaier:2014qza,Ahmadova:2026ggg}). In practice, this corresponds to expanding the sub-loop self-energy $\Sigma_{V_1V_2}(q^2)$ or vacuum polarization function $\Pi_{V_1V_2}(q^2) = \Sigma_{V_1V_2}(q^2)/q^2$ about $q^2 = M_Z^2$ and then expanding the outer loop:
\begin{align}
    &\gamma\text{Z\textendash{}}\gamma \text{ type:}
    \quad \int d^4k \;...\, \Pi_{\gamma Z}((k{+}p_1{+}p_2)^2) \notag \\ &\quad \to \int d^4k \;...\,  \Pi_{\gamma Z}((k{+}p_1{+}p_2)^2) - \int_{k \text{ soft}} d^4k \;...  \, \Pi_{\gamma Z}(M_Z^2)
    , \label{eq:azasub}
    \\[1ex]
    &\text{ZZ\textendash{}}\gamma \text{ type:}
    \quad \int d^4k \;... \, \Sigma_{ZZ}((k{+}p_1{+}p_2)^2) \notag \\ &\quad \to \int d^4k \;... \, \Sigma_{ZZ}((k{+}p_1{+}p_2)^2) - \int_{k \text{ soft}} d^4k \;... \, \bigl[\Sigma_{ZZ}(M_Z^2) + (s-M_Z^2)\,\Sigma'_{ZZ}(M_Z^2)
    \bigr] ,\label{eq:zzasub}
\end{align}
where $p_{1,2}$ are the momenta of the incoming fermions, $k$ is the momentum of the $V_3$-photon, and ``...'' is shorthand for the remainder of the outer loop integral. The remaining one-loop integrals in the last terms of eqs.~\eqref{eq:azasub},\eqref{eq:zzasub} are then evaluated analytically \cite{Beenakker:1988jr,Dittmaier:2003bc} and expanded about $s= M_Z^2$. We have checked that the Z-pole-subtracted results for the $\gamma$Z--$\gamma$ and ZZ--$\gamma$ boxes defined in this way are perfectly smooth in the vicinity of $s=M_Z^2$.

Besides the pole terms in this expansion, we additionally retain logarithmic terms $C_{ijff'} \ln(1-s/M_Z^2)$, since the latter also produce singular behavior near $s= M_Z^2$. Here $C_{ijff'}$ is an $s$-independent coefficient. Since these logarithmic terms are not part of the leading pole term in eq.~\eqref{eq:pole-exp}, they need to be re-added in the form $C_{ijff'} \ln(1-s/s_0)$, \emph{i.e.} with the Z width included, which ameliorates the singular behavior at $s= M_Z^2$.

Boxes with a sub-loop photon self-energy, \emph{i.e.} $V_1=V_2=\gamma$ in Fig.~\ref{fig:diags1}~(a), require a different treatment. For these classes of diagrams, one cannot set the masses of light fermions in the sub-loop self-energy to zero, and the numerical result depends on the chosen input values for those fermion masses \cite{Freitas:2025vax}. For the lightest fermions (such as the electron), the $\gamma\gamma$--Z diagrams exhibit an approximate Z-pole feature in the line-shape, which seems to suggest that a Z-pole subtraction is called for. However, a strict expansion about the Z-pole converges poorly already for $\sqrt{s}=M_Z + \text{ few MeV}$, with the size of the convergence window determined by the electron mass. Therefore, the Z-pole subtraction is meaningless in this case.

Instead, we take the following approach, consistent with other contributions in GRIFFIN: The splitting into pole terms and non-resonant terms, eq.~\eqref{eq:pole-exp}, is applied to the \emph{un-dressed} matrix element, \emph{i.e.} the matrix element without external QED radiation. After computing the different ingredients in \eqref{eq:pole-exp} to the desired order in perturbation theory in GRIFFIN, the matrix element then needs to be dressed with photon emission from or photon exchange between the external legs. In the framework of GRIFFIN, it is generally assumed that this dressing is carried out by an external program. For the $\gamma\gamma$--Z and $\gamma\gamma$--$\gamma$ boxes, however, we have implemented predictions in GRIFFIN for the following reason: These virtual diagrams are connected through the optical theorem to processes of the form $f\bar{f} \to f'\bar{f}'f''\bar{f}''$, where an additional fermion pair $f''\bar{f}''$ is emitted in the final state. In many Monte-Carlo programs, this is treated as a separate partonic process that is not generated by the parton shower (or YFS exponentiation), and thus the corresponding virtual corrections need to be separately provided. For this purpose, a new method \texttt{resvpol} has been implemented in the class \texttt{mat\_SMNNLO2}. 

Within this approach, the results for the $\gamma\gamma$--Z and $\gamma\gamma$--$\gamma$ boxes have been obtained by starting with the tree-level matrix element, separated into pole and non-pole terms,
\begin{align}
    M_{ij(0)} = \frac{Z_{if(0)}Z_{jf'(0)}}{s-s_0} + \frac{G_{if(0)}G_{jf'(0)}}{s}, \label{eq:MBorn}
\end{align}
and dressing it with one-loop-corrected photon propagators between initial-state and final-state external fermions. In practice, this corresponds to computing the $\gamma\gamma$--Z box diagrams with a complex Z mass, whereas the $\gamma\gamma$--$\gamma$ box diagrams do not require any modification. The presence of the Z width inside the $\gamma\gamma$--Z loop smooths out the singular behavior near $s=M_Z^2$.

The two-loop calculation of Ref.~\cite{Freitas:2025vax} leads to a result in terms of numerical dispersion relation integrals that can be evaluated efficiently. Nevertheless, the evaluation time (about 1 CPU-hour per phase-space point) makes a direct implementation of these integrals in GRIFFIN impractical. Instead, for the non-trivial two-loop self-energy, vertex and box contributions, we have generated grids in terms of the relevant parameters. To keep the dimensionality of the grids manageable, the Z and W masses are fixed to the values $M_Z^{\rm exp} = 91.1876$~GeV and $M_W^{\rm exp} = 80.385$~GeV, corresponding to complex-pole mass values $M_Z = 91.1535$~GeV and $M_W = 80.358$~GeV. Varying $M_{Z,W}$ by 5~MeV and 30~MeV, respectively, would change the off-resonance NNLO corrections by a relative amount of about $2\times 10^{-3}$ or less\footnote{In fact, this amount of variation is reached only in regions of phase space where the NNLO corrections are accidentally small, and the variation is typically significantly below $10^{-3}$ for most parameter points.}, while the predicted SM cross-section is affected at the level of ${\cal O}(\lesssim 10^{-5})$, which we deem negligible for practical purposes.

\medskip\noindent
The grids cover the following ranges of parameters:
\begin{itemize}
    \item Center-of-mass energy: $20\gev < \sqrt{s} < 1000\gev$; 
    \item scattering angle: $0 < \theta < \pi$;
    \item top-quark mass: $155\gev < m_t < 195\gev$;
    \item Higgs-boson mass: $10\gev < M_H < 1000\gev$.
\end{itemize}
Within GRIFFIN, linear interpolation is applied to evaluate results for parameter values between grid points. The dominant dependence on $s$ and $\cos\theta$ has been factored out to make the grids flatter and thus the interpolation more accurate. 

The numerical grids also depend on the type of the external fermions $f,f' = \ell,q_u,q_d$, where $\ell,q_u,q_d$ denote leptons, up- and down-type quarks, respectively. For the box diagrams, this leads to a relatively large number of combinations. Instead of generating separate grids for each of these combinations, we identify loop factors that can be factored from the coupling terms of the external fermions. There are two such loop factors for each of the $\gamma\gamma$--$\gamma$, $\gamma\gamma$--Z, $\gamma$Z--$\gamma$, $\gamma$Z--Z, ZZ--$\gamma$, ZZ--Z and WW--W box diagram classes (using again the notation $V_1V_2$--$V_3$ related to Fig.~\ref{fig:diags1}~(a)).

The grids for the $\gamma\gamma$--$\gamma$ and $\gamma\gamma$--Z boxes additionally depend on the masses of the fermions in the photon self-energy sub-loop. Here the light quark masses are understood to be effective mass parameters that absorb some of the non-perturbative QCD effects, such as the threshold masses introduced in Ref.~\cite{Erler:2017knj}. The implemented grid covers the following mass ranges:
\begin{align}
&0.50\mev < m_e < 0.52\mev, &
&0.105\gev < m_{\mu,u,d,s} < 0.35\gev, \notag \\
&1.25\gev < m_{c,\tau} < 1.778\gev, &
&4.1\gev < m_b < 4.8\gev,
\notag
\end{align}
and otherwise the same parameter ranges as above.

\section{Implementation of SMEFT effects in GRIFFIN}
\label{sec:SMEFT}

\paragraph{SMEFT basics}
The SMEFT Lagrangian is formed by adding additional higher-dimensional operators obeying the SM symmetries to the Lagrangian:
\begin{equation}
    \cL_\text{SMEFT} = \cL_\text{SM} + \sum_{i\geq 5}\sum_k \frac{1}{\Lambda^{i-4}}C^{(i)}_k \cO^{(i)}_k.
\end{equation}
There is a long history of exploring contributions from the SMEFT to EWPOs. In particular, the impact of dimension-6 operators that contribute to EWPOs and matrix elements at tree-level has been studied at length~\cite{Grinstein:1991cd,Han:2004az,Pomarol:2013zra,Falkowski:2014tna,Berthier:2015oma,Berthier:2015gja,Efrati:2015eaa,deBlas:2016ojx,Brivio:2017bnu,Ellis:2020unq,deBlas:2022ofj}. The implementation in GRIFFIN~1.2 is restricted to such operators in the Warsaw basis~\cite{Grzadkowski:2010es}. Their general classification is summarized in Table~\ref{tab:OpsEWPO}. It is additionally assumed that all Wilson coefficients are real.
In addition to the setup presented here, extensive work has been done on the question of NLO contributions from the SMEFT to EWPOs; for instance, see Refs.~\cite{Alonso:2013hga,Dawson:2019clf,Dawson:2022bxd,Bellafronte:2023amz,Biekotter:2023xle,Biekotter:2025nln}. 

In GRIFFIN~1.2, the Wilson coefficients are implemented in the class \texttt{SMEFTInval}, which is a child class of the base class \texttt{inval}. Like this class, \texttt{SMEFTInval} has some derived classes which are used to define variations of the input scheme, such as the gauge boson masses in the complex-pole scheme (class \texttt{SMEFTval}) and the W-boson mass in the $G_\mu$ input scheme (see below). In general, \texttt{SMEFTInval} assumes the Wilson coefficients are independent regardless of whether or not certain combinations of indices are physically equivalent. For instance, $C_{ll,1221}$ and $C_{ll,2112}$ are not presumed to be equal. However, for convenience, the class also provides methods that allow for the setting and retrieving of related Wilson coefficients at once. The conventions are defined as follows:
\begin{align}
  {}[C_{ll}]_{iijj} &= C_{ll,iijj}+C_{ll,jjii},\\
  {}[C_{ll}]_{ijji} &= C_{ll,ijji}+C_{ll,jiij},\\
  {}[C_{ee}]_{iijj} &= [C_{ee}]_{ijji}
    = C_{ee,iijj}+C_{ee,jjii}+C_{ee,ijji}+C_{ee,jiij} \label{eq:eqvwcop} ,\\
   {}[C_X]_{iiii} &= C_{X,iiii},
\end{align}
where $[C_X]_{prst}$ denotes the sum of all tensor entries that multiply the same operator, counting each distinct ordering once. All identities in Eq.~\ref{eq:eqvwcop} are derived from current exchange and the Fierz identity. The class \texttt{SMEFTInval} allows the user to choose either \texttt{set()} and \texttt{get()} to access individual entries, or \texttt{setIndependent()} and \texttt{getIndependent()} to access the sums.
\begin{table}[t]
    \centering
    \begin{tabular}{|c||c|}
        \hline 
        Source & Operators \\ \hline \hline
        $\delta \cL_{Zff}$ &  $\mathcal{O}_{\phi D}$, $\mathcal{O}_{\phi WB}$, $\mathcal{O}_{\phi l}^{(1)}$, $\mathcal{O}_{\phi l}^{(3)}$, $\mathcal{O}_{\phi e}$, $\mathcal{O}_{\phi q}^{(1)}$, $\mathcal{O}_{\phi q}^{(3)}$ \\ \hline
        non-resonant & $\mathcal{O}_{\phi u}$, $\mathcal{O}_{\phi d}$, $\mathcal{O}_{ll}$, $\mathcal{O}_{lq}^{(1)}$, $\mathcal{O}_{lq}^{(3)}$, $\mathcal{O}_{ee}$, $\mathcal{O}_{eu}$, $\mathcal{O}_{ed}$, $\mathcal{O}_{le}$, $\mathcal{O}_{lu}$, $\mathcal{O}_{ld}$, $\mathcal{O}_{qe}$ \\ \hline
        $G_\mu$ & $\mathcal{O}_{\phi D}$, $\mathcal{O}_{\phi WB}$, $\mathcal{O}_{ll,1221}$, $\mathcal{O}_{ll,2112}$, $\mathcal{O}_{\phi l,11}^{(3)}$, $\mathcal{O}_{\phi l,22}^{(3)}$ \\ \hline
    \end{tabular}
    \caption{SMEFT operators contributing in GRIFFIN, using the notation of Ref.~\cite{Grzadkowski:2010es}. Flavor indices are suppressed for the first two contribution types.}
    \label{tab:OpsEWPO}
\end{table}

\paragraph{Contributions to EWPOs:}

For the purposes of this work, we examine the leading-order contributions from the SMEFT to EWPOs and matrix elements. What this means is that we only consider shifts to the tree-level terms defined in section~\ref{sec:GRIFFIN}.
Therefore, equations~\eqref{eq:ZVf}--\eqref{eq:ZAf} reduce down to
	\begin{align}
		Z_{Vf}(s) & = v_f^Z(s) = v_{f(0)}^Z(s) + \delta v_{f,\text{SMEFT}}^Z,  \label{eq:ZVftree} \\
		Z_{Af}(s) & = a_f^Z(s) = a_{f(0)}^Z(s) + \delta a_{f,\text{SMEFT}}^Z. \label{eq:ZAftree}
	\end{align}
Consequently, the equations for the effective electroweak mixing angle and the form factors become
	\begin{align}
		\sineff{f} & = \frac{1}{4|Q_f|}\left[1-\text{Re}\frac{v_f^Z(s)}{a_f^Z(s)}\right]_{s=M_Z^2} \approx \frac{1}{4|Q_f|}\left[1-\text{Re}\frac{v_{f(0)}^Z}{a_{f(0)}^Z}\left(1+\frac{\delta v_{f,\text{SMEFT}}^Z}{v_{f(0)}^Z}-\frac{\delta a_{f,\text{SMEFT}}^Z}{a_{f(0)}^Z}\right)\right], \label{eq:sinefftree} \\
		F_A^f & = |a_f^Z(M_Z^2)|^2 \approx |a_{f(0)}^Z|^2+2a_{f(0)}^Z\delta a_{f,\text{SMEFT}}^Z,  \label{eq:FAtree} \\
		F_V^f & =  F_A^f\left[(1-4|Q_f|\sineff{f})^2\right].
	\end{align}
Here the second expression in each row shows the results expanded up to dimension-6 in SMEFT. $F_V^f$ is computed numerically from $F_A$ and $\sineff{f}$ in GRIFFIN, and thus it does not have a rigorous expansion in SMEFT orders. Similarly, when the $f\bar{f}\to f'\bar{f}'$ matrix elements are calculated using the form factors, these will in principle contain terms that are non-linear in $\Lambda^{-2}$.

It only remains to determine the contributions from the SMEFT Wilson coefficients to the vertex form factors. Again, since we examine only the leading-order contributions, these solely come from SMEFT modifications to tree-level couplings in the SM, which can be determined by writing the SMEFT Lagrangian~\cite{Dedes:2017zog,Dawson:2019clf} with the desired parametrization and then projecting out the vector and axial-vector contributions to the vertex form factors, leading to:
	\begin{align}
		\delta v^Z_{f, \text{SMEFT}} & = \frac{a^Z_{f(0)}}{I_{3f}}\left(\delta g_L^{Zf}+\delta g_R^{Zf}\right), \\
		\delta a^Z_{f, \text{SMEFT}} & = \frac{a^Z_{f(0)}}{I_{3f}}\left(\delta g_L^{Zf}-\delta g_R^{Zf}\right),
		\intertext{where}
		\delta g_L^{Zf} &= -\frac{C_{\phi D}}{\Lambda^2}\frac{M_W^2}{8\pi\alpha}\left(2\left(I_{3f}-Q_f\right)-2\left(2I_{3f}-Q_f\right)\frac{M_W^2}{M_Z^2}\right)-\frac{C_{\phi f}^{(1)}}{\Lambda^2}\left(1-\frac{M_W^2}{M_Z^2}\right)\frac{M_W^2}{2\pi\alpha}\nonumber \\ &\quad + I_{3f}\frac{C_{\phi f}^{(3)}}{\Lambda^2}\left(1-\frac{M_W^2}{M_Z^2}\right)\frac{M_W^2}{\pi\alpha}+I_{3f}\frac{C_{\phi WB}}{\Lambda^2}\frac{M_W^2}{\pi\alpha}\frac{M_W}{M_Z^2}\sqrt{M_Z^2-M_W^2},\\
		\delta g_R^{Zf} & = -\frac{C_{\phi f}}{\Lambda^2}\left(1-\frac{M_W^2}{M_Z^2}\right)\frac{M_W^2}{2\pi\alpha}+Q_f\frac{C_{\phi D}}{\Lambda^2}\left(1-\frac{M_W^2}{M_Z^2}\right)\frac{M_W^2}{4\pi\alpha}.
	\end{align}

	Here $f$ as a subscript to a Wilson coefficient refers to either $q/l$ or $e/d/u$, depending on the fermion in the vertex. In the case that $f=\nu$, there is no right-handed contribution to the Z-neutrino vertex, so the $C_{\phi f}$ coefficient does not appear.

    In GRIFFIN~1.2, these contributions are implemented in the classes \texttt{SW\_smeft}, \texttt{FA\_smeft}, and \texttt{FV\_smeft}, which are child classes of the GRIFFIN~1.0 classes that calculate SM predictions for the form factors. These child classes are class templates, where the data type that can be modified is the class which they are inheriting from; i.e., one can choose whether \texttt{SW\_smeft} is added to the LO, NLO, or NNLO SM predictions for $\sineff{f}$.

\paragraph{Contributions to W mass:}

In GRIFFIN, the $G_\mu$ input scheme is realized by computing the W mass from the input value of $G_\mu$ including the relevant corrections. When incorporating the SMEFT, one needs to include the SMEFT shifts to $G_\mu$ when calculating $M_W$~\cite{Berthier:2015oma}. We define the SM tree-level weak-mixing angle through
\begin{align}
\hat{c}_W^2 = \frac{1}{2}
    + \sqrt{\frac{1}{4}
    - \frac{\pi\alpha(0)}{\sqrt{2}G_\mu M_Z^2}},
    \qquad
    \hat{s}_W^2 = 1-\hat{c}_W^2. \label{eq:smcwdef}
\end{align}
The dim-6 SMEFT correction to the squared $W$-boson mass is given by
\begin{equation}
\begin{aligned}
    \delta M_{W,\mathrm{SMEFT}}^2
    ={}& -\frac{\pi\alpha(0)}
    {2G_\mu^2\Lambda^2(\hat{c}_W^2-\hat{s}_W^2)}
    \Biggl[
    2\frac{\hat{c}_W}{\hat{s}_W}C_{\phi WB}
    + \frac{\hat{c}_W^2}{2\hat{s}_W^2}C_{\phi D}
    \\
    &\quad
    + C_{\phi l,11}^{(3)}
    + C_{\phi l,22}^{(3)}
    - \frac{1}{2}C_{ll,1221} - \frac{1}{2}C_{ll,2112}
    \Biggr].
\end{aligned}
\label{eq:deltaMW2smeft}
\end{equation}

To calculate the W mass from $G_\mu$, taking these corrections into account, we iteratively evaluate $M_W$ from the following updated version of eq.~\eqref{eq:Gmu} until the iterations converge at an arbitrarily small limit.

\begin{equation}
    M_{W,n+1}^2
    = M_Z^2\left[
    \frac{1}{2}
    + \sqrt{\frac{1}{4}
    - \frac{\pi\alpha(0)}{\sqrt{2}G_\mu M_Z^2}
    \left(1+\Delta r_{\mathrm{SM}}(M_{W,n})\right)}
    \right]
    + \delta M_{W,\mathrm{SMEFT}}^2.
    \label{eq:MWsmeft}
\end{equation}
The SMEFT correction in Eq.~\eqref{eq:deltaMW2smeft} is kept
fixed throughout the iteration. At tree level, where
$\Delta r_{\mathrm{SM}}=0$, the solution is obtained directly.
Due to these iterations and the implicit dependence of $\Delta r$ on $M_W$, this procedure will lead to results that are not strictly linear in $\Lambda^{-2}$. Additional accidental higher-order terms in $\Lambda^{-2}$ are generated when the SMEFT-corrected value for $M_W$ is inserted in the calculation of form factors and matrix elements. Nevertheless, all results are fully consistent to ${\cal O}(\Lambda^{-2})$.
 
In GRIFFIN~1.2, the SMEFT corrections to the W mass are implemented in the class \texttt{SMEFTvalGmu}. This class is derived from \texttt{SMEFTInput}, but has additional methods that allow for the computation of the W mass from $G_\mu$ and the relevant Wilson coefficients. As with \texttt{SMEFTval}, this class calculates the gauge boson masses in the complex-pole scheme.
\paragraph{Contributions to off-resonance}

Finally, there are non-resonant terms from the four-fermion operators that contribute to the $f\bar{f} \to f'\bar{f}'$ matrix elements. At leading order in $\Lambda^{-2}$ and when neglecting external fermion masses, only some of these operators will contribute to cross-sections and other observables. Additionally, the four-quark operators are not yet implemented in GRIFFIN, given that the library also does not provide QCD corrections for these types of processes and thus is lacking a complete phenomenological description in the SM.
For $f=f'=\ell$, where $\ell=e,\mu,\tau$, the amplitude receives additional four-fermion operator contributions as well as SMEFT corrections in the vertices of the $t$-channel Z exchange contribution, both of which are taken into account in our implementation.
Four-fermion operators contributing to scattering between a charged lepton and a neutrino of the same generation are also implemented, but note that currently GRIFFIN does not include the $t$-channel W exchange required to calculate the full amplitude.
When the $f\bar{f} \to f'\bar{f}'$ matrix elements are used to calculate cross-sections, the SMEFT contributions will include terms that are formally of a higher order than just $\Lambda^{-2}$ in the SMEFT expansion.

As with the EWPO contributions, the four-fermion contact interactions are most easily extracted from the SMEFT Lagrangian~\cite{Dedes:2017zog} by projecting out the left- and right-handed components. For $f\bar f\to f'\bar f'$, table~\ref{tab:contacts4f} gives these
dimensionless chiral coefficients $g_{ab}$, where $a,b=L,R$ refer to
the incoming and outgoing currents, respectively. In the convention of GRIFFIN's chiral structure, given in
eq.~\ref{eq:current-decomposition}, the four-fermion operators
give the contact amplitudes in eqs.~\ref{eq:contactVV}--\ref{eq:contactAA}.
    \begin{table}[t]
\centering
\small
\renewcommand{\arraystretch}{1.27}
\begin{tabular*}{\linewidth}{@{\extracolsep{\fill}}lcccc@{}}
\toprule
$(f,f')$ & $g_{LL}$ & $g_{LR}$ & $g_{RL}$ & $g_{RR}$ \\
\midrule
$(\ell_i,\ell_j)$, $i\ne j$ & $[C_{ll}]_{iijj}+[C_{ll}]_{ijji}$ & $C_{le,iijj}$ & $C_{le,jjii}$ & $[C_{ee}]_{iijj}$ \\
$(\ell_i,\ell_i)$ & $4[C_{ll}]_{iiii}$ & $C_{le,iiii}$ & $C_{le,iiii}$ & $4[C_{ee}]_{iiii}$ \\
$(\ell_i,\nu_j)$ & $(1+\delta_{ij})[C_{ll}]_{iijj}$ & $0$ & $C_{le,jjii}$ & $0$ \\
$(\nu_i,\nu_j)$, $i\ne j$ & $[C_{ll}]_{iijj}+[C_{ll}]_{ijji}$ & $0$ & $0$ & $0$ \\
\midrule
$(\ell_i,u_j)$ & $C_{lq,iijj}^{(1)}-C_{lq,iijj}^{(3)}$ & $C_{lu,iijj}$ & $C_{qe,jjii}$ & $C_{eu,iijj}$ \\
$(\ell_i,d_j)$ & $C_{lq,iijj}^{(1)}+C_{lq,iijj}^{(3)}$ & $C_{ld,iijj}$ & $C_{qe,jjii}$ & $C_{ed,iijj}$ \\
$(\nu_i,u_j)$ & $C_{lq,iijj}^{(1)}+C_{lq,iijj}^{(3)}$ & $C_{lu,iijj}$ & $0$ & $0$ \\
$(\nu_i,d_j)$ & $C_{lq,iijj}^{(1)}-C_{lq,iijj}^{(3)}$ & $C_{ld,iijj}$ & $0$ & $0$ \\
\bottomrule
\end{tabular*}
\caption{Chiral coefficients for $f\bar f\to f'\bar f'$, with
$\ell=(e,\mu,\tau)$, $\nu=(\nu_e,\nu_\mu,\nu_\tau)$, $u=(u,c)$ and
$d=(d,s,b)$. For the reverse process, interchange $g_{LR}$ and $g_{RL}$
while keeping the generation labels attached to the same fermions.}
\label{tab:contacts4f}
\end{table}
\begin{align}
  4\Lambda^2 M^{4f}_{VV} &= g_{LL}+g_{LR}+g_{RL}+g_{RR}, \label{eq:contactVV}\\
  4\Lambda^2 M^{4f}_{VA} &= g_{LL}-g_{LR}+g_{RL}-g_{RR}, \label{eq:contactVA}\\
  4\Lambda^2 M^{4f}_{AV} &= g_{LL}+g_{LR}-g_{RL}-g_{RR}, \label{eq:contactAV}\\
  4\Lambda^2 M^{4f}_{AA} &= g_{LL}-g_{LR}-g_{RL}+g_{RR}. \label{eq:contactAA}
\end{align}
For example, in the case of $\ell_i^+\ell_i^-\to\ell_j^+\ell_j^-$ with $i\ne j$,
eq.~\eqref{eq:contactVV} gives
\begin{align}
  4\Lambda^2 M^{4f}_{VV}
  = [C_{ll}]_{iijj}+[C_{ll}]_{ijji}+[C_{ee}]_{iijj}
    +C_{le,iijj}+C_{le,jjii}.
\end{align}
For $(f,f')=(\ell_i,\ell_j)$ the crossed contraction of $\cO_{le}$
also gives
\begin{equation}
  M^{4f}_{SS}=M^{4f}_{PP}=\frac{\delta_{ij}}{\Lambda^2}C_{le,iiii}.
  \label{eq:contactSP}
\end{equation}
In principle, for $i\neq j$, the flavor-off-diagonal operators such as $\mathcal{O}_{le,1221}$ and $\mathcal{O}_{le,2112}$ generate scalar and pseudoscalar structures after a Fierz transformation. However, in the limit of massless external fermions, they don't interfere with the SM amplitude at $\mathcal{O}(\Lambda^{-2})$. Their contributions are omitted in the present implementation.

In GRIFFIN~1.2, these contributions are implemented in the class \texttt{matelsmeft}, which inherits from the class \texttt{mat\_SMNNLO} defined in GRIFFIN~1.0. Similar to the form factors, this is a class template which can be set to the user's desired level of SM precision.

\paragraph{Comparison with existing literature}

As a check of the SMEFT implementation, we compare the GRIFFIN predictions with the LO
results of Ref.~\cite{Biekotter:2025nln}  for the $W$-boson pole mass, the partial width $\Gamma_\mu\equiv\Gamma(Z\to\mu^+\mu^-)$
and the muon left--right asymmetry $A_\mu$. We take $M_W$ and $A_\mu$
from the ancillary files and evaluate $\Gamma_\mu$ using Eq.~(D.1) of
Ref.~\cite{Biekotter:2025nln}.

At tree level, neglecting the muon mass and final-state QED radiation,
the GRIFFIN form factors give
\begin{align}
  \Gamma_\mu &= \frac{M_Z}{12\pi}\bigl(F_A^\mu+F_V^\mu\bigr),
  \label{eq:ewpo-smeft-gamma-mu}\\
  A_\mu &= \frac{\Gamma_L^\mu-\Gamma_R^\mu}{\Gamma_L^\mu+\Gamma_R^\mu}
          = \frac{2\tilde{Q}_V^\mu}{1+\tilde{Q}{_V^\mu}^2},\qquad\tilde{Q}_V^\mu = 1-4\sineff{\mu},
  \label{eq:ewpo-smeft-a-mu}
\end{align}
where $\Gamma_{L,R}^\mu$ are the partial widths for left- and right-handed
muons, as in Eq.~(A.2) of Ref.~\cite{Biekotter:2025nln}.
In the $G_\mu$ scheme, GRIFFIN takes the square root of the corrected
$M_W^2$ and computes $F_V^\mu$ from $F_A^\mu$ and $\sineff{\mu}$ without
re-expanding. This retains some non-linear effects of SMEFT.
For the LO comparison through $\mathcal{O}(\Lambda^{-2})$, we linearize each observable using the re-scaling $C_i\to tC_i$ and
\begin{align}
  X_{\rm LO}^{\rm lin}(C) &=
  X_{\rm LO}(0) +
  \left.\frac{\mathrm d}{\mathrm dt}X_{\rm LO}(tC)\right|_{t=0}.
  \label{eq:ewpo-smeft-linear}
\end{align}
Following Appendix~C of Ref.~\cite{Biekotter:2025nln}, we replace
$\alpha(M_Z)$ by $\alpha(0)$ in the LO expressions. Both calculations use
\begin{align}
  \begin{aligned}
    \alpha(0)^{-1}  &= 137.03599976, \\
    G_\mu           &= 1.166379\times10^{-5}\,\mathrm{GeV}^{-2}, \\
    M_Z^{\rm pole}  &= 91.1535\,\mathrm{GeV}.
  \end{aligned}
  \label{eq:ewpo-smeft-inputs}
\end{align} For $\Lambda=1\,\mathrm{TeV}$,
the nonzero dimensionless Wilson coefficients in GRIFFIN are
\begin{align}
  C_{\phi WB}          &= 0.010, &
  C_{\phi D}           &= -0.005, &
  C_{\phi e,11}        &= -0.004, &
  [C_{ll}]_{1221}       &= 0.008, \notag\\
  C_{\phi l,11}^{(1)} &= 0.002, &
  C_{\phi l,11}^{(3)} &= 0.003, &
  C_{\phi l,22}^{(3)} &= 0.006.
  \label{eq:ewpo-smeft-benchmark}
\end{align}
In the symmetric convention of Ref.~\cite{Biekotter:2025nln}, this gives
$C_{ll,1221}=C_{ll,2112}=0.004/\Lambda^2$.
\begin{table}[htbp]
\centering
\small
\renewcommand{\arraystretch}{1.13}
\begin{tabular*}{\linewidth}{@{\extracolsep{\fill}}lcccc@{}}
\toprule
 & Ref.~\cite{Biekotter:2025nln} & \multicolumn{3}{c}{GRIFFIN} \\
\cmidrule(lr){3-5}
Observable & LO & LO linearized & LO & NNLO+ $\Delta r$ \\
\midrule
$M_W^{\rm pole}\,[\mathrm{GeV}]$ & 80.8664145 & 80.8664145 & 80.8664085 & 80.2970556 \\
$\Gamma_\mu\,[\mathrm{MeV}]$ & 84.7344853 & 84.7344853 & 84.7351338 & 80.8145007 \\
$A_\mu$ & \phantom{0}0.2914035 & \phantom{0}0.2914035 & \phantom{0}0.2914089 & \phantom{0}0.2073933 \\
\bottomrule
\end{tabular*}
\caption{EWPOs in the $G_\mu$ scheme with tree-level $Z\mu\bar\mu$ vertices.
The last two columns retain nonlinear terms. Only the last uses the
NNLO+ SM value of $\Delta r$ to determine $M_W$.}
\label{tab:ewpo-smeft-predictions}
\end{table}

The agreement with Ref.~\cite{Biekotter:2025nln} provides a numerical
cross-check of the SMEFT implementation at $\mathcal{O}(\Lambda^{-2})$.
For the benchmark considered here, the additional nonlinear contributions
retained by GRIFFIN are several orders of magnitude smaller than the SM
radiative corrections entering through $\Delta r$. 
On the other hand, the table shows that higher-order SM corrections are very important for accurate predictions of observables within the SMEFT framework, and GRIFFIN provides state-of-the-art results for these corrections.


\section{Summary}
\label{sec:summ}

This article describes recent updates to the \texttt{C++} GRIFFIN package. In version 1.1, support for identical initial- and final-state fermion scattering and higher-order mixed electroweak-QCD corrections to off-resonant contributions to the fermion scattering matrix elements has been added. In addition, a shift was made in how the matrix elements themselves are constructed, although the result itself has not changed. 

In GRIFFIN~1.2, some changes were made to the underlying implementation of the code. First, to define input parameters, fermion flavors, currents, and Wilson coefficients, GRIFFIN now uses \texttt{C++} enumerations instead of preprocessor directives. In addition, the classes have been revised to prevent memory leaks that were present in earlier editions. GRIFFIN~1.2 also contains two large updates. First, the recent NNLO fermionic electroweak corrections to the off-resonance matrix elements were added by generating a set of grids over the relevant parameters for the non-trivial contributions. Where necessary, we subtract the necessary terms for the unphysical Z-resonance singularities. We also treat the dependence on the fermion mass in diagrams where the photon energy can become soft. Secondly, we add leading-order SMEFT contribution terms to GRIFFIN. These include both corrections to the $Zf\bar{f}$ vertex and the off-resonance matrix elements, as well as the SMEFT corrections to $G_\mu$. To support these additions, the library has been reorganized to highlight a core set of classes that both the SM and the SMEFT implementations use. New derived classes are added to incorporate the SMEFT contributions to the form factors, matrix elements, and calculation of $M_\PW$ from $G_\mu$.

To continue to increase the precision of BSM fits for EWPOs, future work could consider additional contributions from SMEFT, including the impact from next-to-leading order terms in GRIFFIN's structure, loop corrections in the SMEFT, or higher-dimensional operators. In addition, one could improve the Standard Model precision by adding processes such as $t$-channel W-boson-mediated $l\to\nu_l$ scattering.


\section*{Acknowledgments}

The authors acknowledge useful discussions with Alan Price, Sam Homiller, and Marek Sch\"onherr.
This work has been supported in part by the U.S.~National Science Foundation Grant No.\ PHY-2412696. LC is supported by the Cluster of Excellence 
{\em Precision Physics, Fundamental Interactions, and Structure of Matter\/} 
(PRISMA$^{++}$ EXC 2118/2) funded by the German Research Foundation (DFG) 
within the German Excellence Strategy (Project ID 390831469).


\bibliographystyle{JHEP}{}
\bibliography{GRIFFIN1p2}

\end{document}